\documentclass[pdflatex,sn-mathphys-num]{sn-jnl}

\usepackage{graphicx}%
\usepackage{multirow}%
\usepackage{amsmath,amssymb,amsfonts}%
\usepackage{amsthm}%
\usepackage{mathrsfs}%
\usepackage[title]{appendix}%
\usepackage{xcolor}%
\usepackage{textcomp}%
\usepackage{manyfoot}%
\usepackage{booktabs}%
\usepackage{algorithm}%
\usepackage{algorithmicx}%
\usepackage{algpseudocode}%
\usepackage{listings}%
\usepackage{array}
\usepackage{booktabs}

\theoremstyle{thmstyleone}%
\theoremstyle{thmstyletwo}%

\theoremstyle{thmstylethree}%

\begin{document}

\title[Article Title]{Auditing Mathematics Curriculum for AI-Era Scientific Practices: A Generative-AI-Assisted Framework}


 \author*[1]{\fnm{Qingyun} \sur{Pei}}\email{qingyun.pei@kean.edu}



\affil*[1]{\orgdiv{The College of Business and Public Management}, \orgname{Kean University}, \orgaddress{\street{1000 Morris Avenue}, \city{Union}, \postcode{07083}, \state{New Jersey}, \country{United States}}}




\abstract{Generative AI, computational modeling, and data-intensive evidence are reshaping scientific work, raising questions about their representation in intended K--12 curricula. This exploratory case study presents a generative-AI-assisted curriculum audit framework to examine alignment between a written high school mathematics pathway and an external occupational-skills benchmark derived from O*NET Data Scientists profile. Curriculum objectives were extracted through deterministic parsing and rule-based natural language processing, then mapped to predefined mathematical entities and benchmark skills using an ontology-constrained large language model. After filtering low-information and out-of-scope records, the primary sample contained 1,463 course-scope-valid Core\_Math rows, aggregated into 1,203 objective--entity and 154 course--entity observations. Alignment varied across the five-course pathway and mathematical domains. AP Calculus and Geometry showed the strongest and weakest course-level alignment, respectively. Domain-level alignment was strong for Statistics and Calculus and weaker for Geometry and Trigonometry. Cognitive demand exhibited weak row-level associations with skill matching, which were not statistically significant in the adjusted models. At the course-entity level, the maximum cognitive demand was positively associated with unique skill coverage. This framework reveals alignment patterns in written curricula through a constrained, traceable workflow without making claims about enacted instruction, student learning, or overall curriculum quality.}




\maketitle

\section{Introduction}\label{sec1}

Scientific studies increasingly rely on data, computational models, and quantitative evidence. Generative AI offers new ways to organize information and produce representations, while raising questions about interpretation, reliability, and human judgment ~\citep{xu2026deep}. In science education, these developments raise a key question: How are the mathematical foundations of data-intensive and model-based work represented in intended K-12 curricula? Written curricula cannot establish what teachers enact, what students learn, or whether students are prepared for further study or employment.

High-school mathematics provides a relevant setting for examining this question. Algebra, functions, statistics, modeling, and calculus offer different ways to represent relationships, analyze uncertainty, describe change, and connect quantitative evidence with claims ~\citep{bookstein2014measuring}. These domains may relate to data-intensive work, but their presence in a curriculum does not demonstrate student competency. Curriculum analysis can identify how this content varies across mathematical pathways.

Course titles provide limited evidence. A pathway may include Algebra I, Geometry, Algebra II, AP Precalculus, and AP Calculus; however, these labels do not reveal which mathematical domains and entities are emphasized or the cognitive demands of the stated objectives. Systematic comparison is also challenging because curriculum documents may combine substantive objectives with topic headings, instructional language, examples, and standards drawn from external courses. Treating all extracted passages as equivalent evidence may distort curriculum alignment estimates.

This highlights the need for methods that structure heterogeneous curricula while retaining traceable evidence for review. Manual analysis may provide a disciplinary insight but may be difficult to apply consistently. Computational text analysis may assist with extraction and classification~\citep{allahyari2017brief}; however, unrestricted model-generated judgments may be difficult to inspect and introduce plausible but unsupported mappings. Therefore, generative AI is most defensible as a restricted research instrument guided by explicit categories and filtering rules, rather than as an autonomous evaluator of curriculum quality.

This study presents a generative-AI-assisted curriculum audit framework for a five-course high school mathematics pathway comprising Algebra I, Geometry, Algebra II, AP Precalculus, and AP Calculus. It extracts curriculum objectives, maps mathematical entities through a predefined ontology, removes low-information and out-of-course-scope materials, and retains structured records for tracing classifications to the curriculum text. Alignment was examined against an external occupational-skills benchmark derived from skills associated with Data Scientists in the O*NET database. This benchmark represents a selected set of data-intensive, quantitative, and model-based occupational demands.
This study was guided by the following three research questions:

\begin{itemize}
    \item How can a generative-AI-assisted, ontology-constrained, and human-auditable pipeline transform unstructured high school mathematics curricula into structured evidence for curriculum audit?
    \item To what extent does a high school mathematics pathway align with an external proxy benchmark for data-intensive scientific practices?
    \item How is the cognitive demand of curriculum objectives associated with alignment across the row, objective–entity, and course–entity levels?
\end{itemize}

This study offers methodological and empirical contributions. Methodologically, it demonstrates how constrained generative-AI-assisted processing enables traceable, multilevel analysis of unstructured curriculum documents. Empirically, it examines alignment with the selected occupational-skills benchmark across courses, mathematical domains, and entities. By separating course labels from course content, this study provides a more granular account of written curriculum alignment while maintaining clear boundaries concerning what curriculum documents can show.

\section{Literature Review}\label{sec2}

\subsection{Data-Intensive Scientific Practice and Its Mathematical Foundations}
Previous STEM reforms often emphasized national scientific capacity, participation in STEM pathways, specialized programs, and technology-supported instruction~\citep{bjork2005special, stine2008america, sawruk2015policy, kang2019review, simeon2022evolution, xu2026deep}. More recent discussions have examined how data, computational methods, and generative AI are changing scientific knowledge production and evaluation. From a science-education perspective, this shift has highlighted students’ opportunities to interpret data, use models, construct explanations, and evaluate quantitative evidence rather than merely acquire disciplinary content~\citep{mangiri2024exploring}.

Earlier studies on AI in K–12 science education emphasized interpretation and trust. Recent AI-supported activities increasingly involve data interpretation and computational thinking~\citep{ale2025scientific}, whereas generative AI introduces epistemic questions about evaluating AI-generated information and evidence~\citep{zhong2026re}. Commonly available data practices in schools may rely on relatively small student-generated datasets and familiar tools, such as calculators and spreadsheets~\citep{rosenberg2022big}. Such practices remain educationally useful; however, they differ from the scale and computational mediation of many contemporary scientific and occupational settings.

Mathematics provides a conceptual foundation for these practices. Mathematical proficiency supports quantifying variables, identifying patterns, developing predictions, and using evidence in scientific explanations~\citep{mayes2012exploring}. The effective integration of mathematics and science requires mathematics to function within explanation and inquiry rather than merely appearing alongside scientific content~\citep{de2020practices}. Computational thinking studies suggest that structured computational reasoning can be integrated into K–12 mathematics and other STEM subjects, rather than being confined to computer science courses~\citep{lee2022computer, ye2023integration, yeni2024interdisciplinary}. Similarly, K–12 data-science education connects mathematics and statistics with computing and domain knowledge~\citep{mike2023birth, lee2025advancing}, reinforcing the importance of data literacy in mathematics curricula~\citep{mangiri2024exploring, weiland2022transforming}.

These studies establish mathematics’ relevance to data-intensive practice but do not show that mathematical content demonstrates student competence. Curriculum evidence can indicate what knowledge and practices are represented, but not how instruction was enacted or what students learned.

\subsection{From Course Pathways to Written Curriculum Evidence}
Related studies examined associations between secondary STEM course-taking and STEM participation. Advanced mathematics and applied STEM coursework are associated with STEM-major selection and career expectations~\citep{gottfried2016supporting, gottfried2018secondary, nitzan2022secondary}. Mathematics achievement, mentoring, school opportunities, and structural inequalities also shape participation; however, course enrollment is only part of a broader educational process~\citep{lebeau2012student, murillo2018analysis}.

Previous course-taking studies established the importance of educational pathways; however, they provide limited information about individual courses’ content. Identical course titles may encompass different objectives, domains, and levels of cognitive demand. Including Algebra II or AP Calculus in a pathway does not reveal the extent to which written objectives emphasize modeling, data analysis, uncertainty, or quantitative interpretation. Therefore, curriculum-level analysis requires additional evidence.

Written curricula provide such evidence. They identify objectives and content expectations; however, they do not document classroom implementation, instructional quality, or learning outcomes. Additionally, curriculum documents are analytically heterogeneous in content delivery and structures. Meanwhile, broad phrases may lack sufficient mathematical information for classification, whereas cross-course standards may introduce concepts not substantially represented in the focal course. An audit that treats all extracted text as equivalent course evidence may overstate or mischaracterize alignment. Therefore, valid curriculum analysis requires granular content identification and rules to distinguish substantive course content from generic or out-of-scope materials.

\subsection{Computational Curriculum Audit and Restricted Generative AI}
Curriculum analytics provide methods for converting educational documents into structured evidence. Learning analytics and natural language processing have been applied to curriculum texts, course descriptions, and program documents~\citep{gottipati2014learning, mcnamara2017natural, macfadyen2020content}. NLP-based approaches have supported comparisons of course goals and content and the identification of potential curriculum misalignment~\citep{rashtian2020harnessing}. Other studies linked curriculum texts to external skills or expectations~\citep{green2019revisiting, russell2024mapping, quince2025towards}. More recently, AI-assisted approaches have been used to align higher education curricula with the abilities required by the labor market~\citep{nyale2026intelligent, sunday2026ai}. These studies demonstrated the analytic potential of curriculum text while emphasizing the need to preserve sufficient contextual and procedural information to interpret computational classifications.

Generative AI can further support objective extraction and map diverse curriculum language to common categories. Its flexibility is useful for heterogeneous documents; however, unrestricted model outputs can be unstable, difficult to inspect, or shaped by implicit assumptions in prompts, categories, and external benchmarks. Therefore, human-centered and transparent AI studies emphasize maintaining human judgment and review in consequential educational applications~\citep{yang2021human, rai2023ethical, warr2025uncovering}.

These concerns favor constrained, assisted use of generative AI in curriculum audits. A model can help structure text without determining whether a curriculum is effective or valuable. Predefined ontologies restrict permissible classifications; preserved source text supports traceability; and explicit filtering rules distinguish substantive objectives from low-information or out-of-scope materials. These properties support human review but do not establish the accuracy or validity of every classification.

Therefore, a methodological gap exists. Previous studies established connections between mathematics, computational thinking, data literacy, and scientific reasoning, whereas curriculum analytics demonstrated the potential for computational analysis of educational texts. Transparent procedures for using generative AI to examine written K–12 mathematics curricula at multiple levels while constraining model judgment and retaining an inspectable audit trail remain underdeveloped. This study addresses this gap with an exploratory generative-AI-assisted framework that structures curriculum objectives and compares their mathematical content with a selected occupational-skills benchmark.

\section{Data and Case Context}\label{sec3}

\subsection{Research Design}
This study employed a case study design to develop a generative-AI-assisted curriculum audit framework for examining the alignment between high school mathematics curricula, the AI era, and data-intensive scientific practices. Owing to curriculum reform and development, the current high school curriculum system often covers richer content but also introduces unstructured information, including teaching objectives, standards, mathematical topics, teaching language, and interdisciplinary connections. Conducting a large-scale systematic review of such information is often challenging, particularly when assessing whether existing STEM curricula support emerging forms of scientific practice.

This study used generative AI as a constrained analytical component within a larger human-auditable pipeline. A large language model assists in mapping curriculum evidence using explicit ontological, filtering, and validation procedures.

 \subsection{Curriculum Data}
Curriculum data comprised documents from regular public high school mathematics pathways that included five courses: Algebra I, Geometry, Algebra II, AP Precalculus, and AP Calculus. These courses represent a typical secondary mathematics sequence in which students encounter algebraic reasoning, functions, geometry, trigonometry, modeling, precalculus concepts, calculus, and related forms of quantitative reasoning. Given that high school mathematics provides foundational preparation for scientific practice, this pathway is useful for examining how intended curriculum opportunities may support the AI era and data-intensive scientific practices.

Notably, the original curricula were not designed for computational analysis. These include curriculum objectives, unit descriptions, standard-related statements, teaching segments, mathematical topics, and content that extends beyond the scope of the curriculum. Simply extracting the entries from these documents may lead to erroneous interpretations of out-of-scope content as evidence of the course's instructional focus. For example, confidence intervals may appear within formal Algebra II curriculum standards; however, their mathematical content should not be automatically classified in the Algebra domain. Therefore, domain assignment was based on each objective’s content rather than on the source course title. Thus, the analytical framework included a course-scope validity procedure to distinguish course-relevant mathematical content from cross-course or generic curriculum languages.

\subsection{External Proxy Benchmark for Data-Intensive Scientific Practices}

This study used skills associated with the occupational profiles of Data Scientists in the O*NET database as an external proxy benchmark for data-intensive scientific practices in contemporary STEM studies ~\citep{onet_data_scientists_2026, onet_database_2026}. The benchmark was not considered a complete representation of scientific practice, nor was it framed as a workforce-training analysis. Instead, the selected benchmark was an important dimension of contemporary scientific practice: data-intensive, model-based, quantitative, and computationally mediated. These practices include analyzing data, constructing and evaluating models, interpreting quantitative relationships, communicating evidence, and using computational tools to support knowledge production and decision-making.

The selected profile offers a focused external reference for examining quantitative and computational competencies represented in the mathematics curriculum.

\subsection{Primary Analysis Sample}
The final primary analysis sample only consisted of course-scope-valid ”Core\_Math“ rows. This sample was constructed through a multistage preprocessing and validation process. The final sample included 1,463 curriculum rows across five courses. These rows generated 1,203 objective-by-entity rows and 154 course-by-entity rows for multilevel alignment analysis.

Two broader samples were retained for preprocessing diagnostics. First, the quality-filtered sample included 2,708 rows but contained cross-course standards; therefore, it was not appropriate for primary analysis. Second, a course-scope-filtered sample, including non-core rows, included 1,655 rows but contained “General\_Topic” and “Instructional\_Noise” categories. Therefore, the final primary sample of 1,463 course-scope-valid “Core\_Math” rows was used for all primary results. This sample construction procedure ensured that the analysis focused on valid substantive mathematical content within the scope of each course.

\section{Methodology: A Generative-AI-Assisted Curriculum Audit Framework}\label{sec4}
\subsection{Overview of the Analytic Framework}
\begin{figure}[!htbp]
    \centering
    \includegraphics[
        width=\textwidth,
        keepaspectratio
    ]{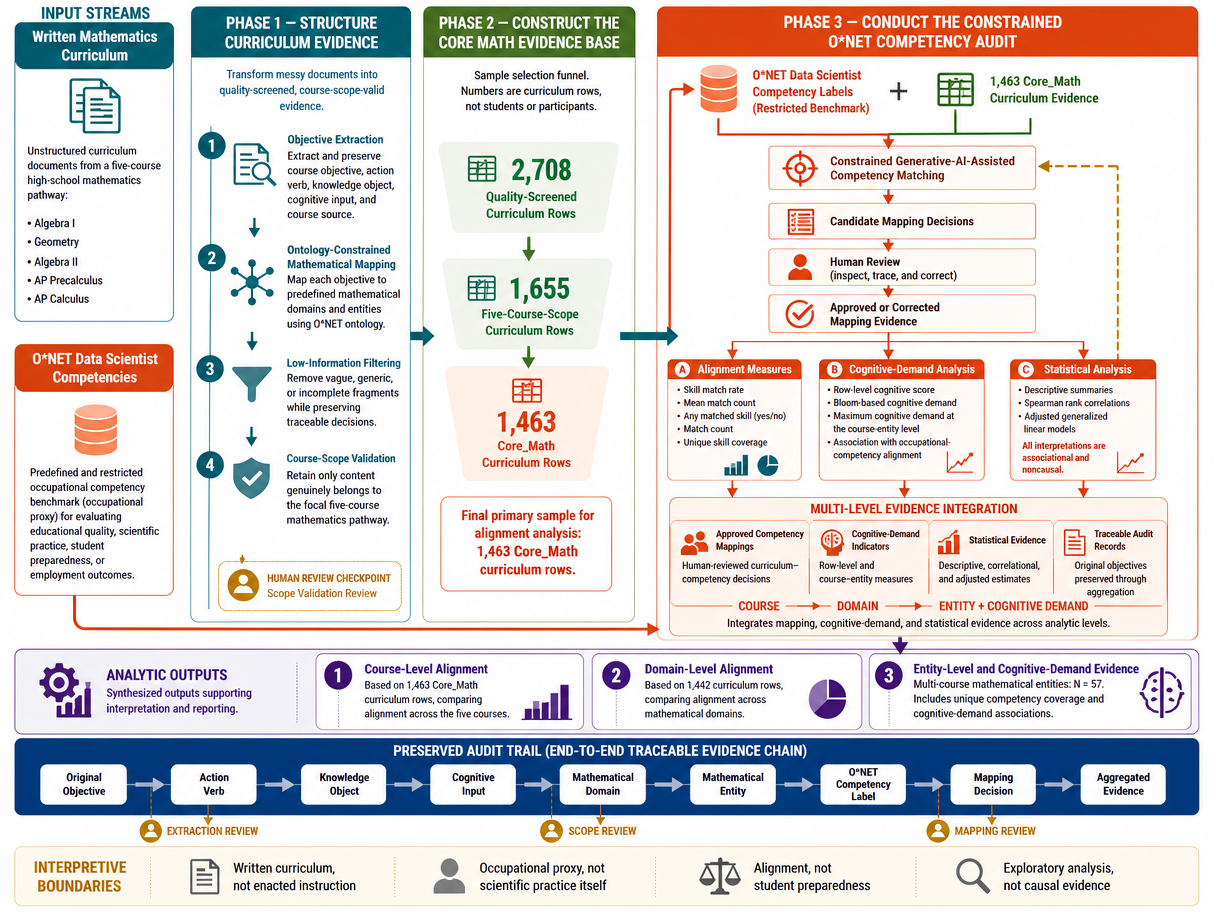}
    \caption{Generative-AI-assisted curriculum-audit workflow. The human-review components represent configurable audit checkpoints through which researchers or subject-matter experts can inspect, document, approve, or revise candidate mapping decisions.}
    \label{fig:pipeline}
\end{figure}

This study used a generative-AI-assisted curriculum-audit workflow to convert unstructured curriculum documents into a structured dataset to examine the alignment between the intended mathematics curriculum and an external occupational benchmark. The workflow comprised five stages: (1) objective extraction and action–object identification, (2) mathematical-entity mapping, (3) curriculum-row classification and filtering, (4) matching to O*NET Data Scientists’ occupational skills, and (5) multilevel descriptive and associational analyses. Figure \ref{fig:pipeline} presents the complete analytical workflow.

Generative AI was only used during the constrained mapping stage. Initial objective extraction, action–object identification, course-scope filtering, cognitive-demand scoring, and statistical analyses were performed using deterministic or rule-based computational procedures. The resulting data retained the original curriculum objective along with all derived fields, allowing individual classifications and matches to be traced back to their source text.

\subsection{Objective extraction and action–object identification}
In the first stage, curriculum objectives were extracted from the source documents using deterministic parsing rules based on document structure, headings, line breaks, and objective-like text patterns. Objective extraction was not performed using a generative language model.

Subsequently, rule-based natural-language-processing procedures, implemented with spaCy, were used to identify the principal action verb and associated mathematical knowledge object for each objective. Dependency parsing and lemmatization supported this identification. The action verb represented the student’s primary action expressed in the objective, whereas the knowledge object represented the mathematical content on which that action operated.

An objective containing multiple actions or mathematical objects can generate more than one action–object row. Each resulting row retained its original objectives and source course. A Cognitive Input field was constructed by concatenating the extracted action verbs and knowledge objects for use in the cognitive-demand scoring procedure. 
\subsection{Mathematical-entity ontology and constrained mapping}
The mathematical ontology contained 57 standardized entities organized into 10 domains: Algebra, Functions, Geometry, Trigonometry, Statistics, Modeling, Number Systems, Calculus, Reasoning, and Precalculus/Calculus. It was developed using a hybrid deductive and iterative process. The initial categories were derived from the principal secondary mathematics content areas represented by the focal course pathways. During the diagnostic workflow development, intermediate mapping outputs were reviewed to identify recurrent content that was not adequately represented, and the ontology was refined accordingly.

The ontology and course-scope specifications were frozen before the final mapping and primary analyses. No entities were added, and no final rows were manually reclassified after inspection of the reported analytical results.

The extracted curriculum rows were mapped to a predefined ontology using the OpenAI gpt-4.1-mini model through the OpenAI API. The model received the restricted ontology and benchmark-skill list, and was instructed to return structured fields, including the curriculum label, entity identifier, entity group, entity domain, matched occupational skills, and a brief classification rationale. The temperature was set to 0.0, and one mapping output was generated for each row in the final run. The model did not permit the creation of new mathematical entities or occupational-skill labels.

Each extracted row was assigned a primary mathematical entity. However, an original objective may be associated with multiple entities if it produced multiple action–object rows. Therefore, entity assignment was single-label at the extracted-row level but potentially multi-entity at the original-objective level.
\subsection{Curriculum classification and filtering}
During constrained mapping, each extracted row was classified as Core\_Math, General\_Topic, or Instructional\_Noise. Core\_Math identified the rows containing stable mathematical content that could be assigned to the mathematical ontology. General\_Topic identified broad instructional and curricular statements without a sufficiently stable mathematical object. Instructional\_Noise identified the extraction artifacts or generic action–object phrases that did not provide analyzable mathematical content.

Predefined low-information rules were applied to remove records that lacked sufficient substantive content. These rules operated separately from the Course-scope filtering.

Course-scope validity was determined after ontology mapping through a predefined deterministic mapping file rather than through an additional LLM judgment. The file linked each focal course to the mathematical entities considered within its intended scope. The specifications were based on the district course sequence and curriculum organization, conventional secondary mathematics course boundaries, and the finalized ontology.

Each row’s assigned entity was compared with the permitted entities for its source course. Rows containing valid mathematical content but mapped to an entity outside the focal course scope were excluded from the primary course-level sample to limit cross-course contamination; they were not reclassified as instructional noise. The domain classification was determined by the content of the objective rather than the course title. Consequently, the content appearing within a course standard was not automatically assigned to the course’s nominal mathematical domain.

The filtering process produced 2,708 quality-filtered and 1,655 course-scope-filtered rows. Restricting the data to course-scope-valid Core\_Math records resulted in a primary analytical sample with 1,463 rows. These records comprised 1,203 objective–entity and 154 course–entity combinations.

\subsection{External occupational benchmark and skill matching}
The external benchmark was based on the O*NET occupational profile for Data Scientists (O*NET-SOC 15-2051.00). The frozen benchmark contained 32 O*NET-derived occupational skill descriptors. Given that O*NET describes occupational requirements rather than educational standards, the benchmark was considered an external proxy for data-intensive occupational competency demands, and not as a comprehensive representation of scientific practice or educational quality.

Curriculum–skill matching was conducted at the extracted-row level. Each submitted record included the original curriculum objective, extracted action verbs, knowledge objects, cognitive inputs, and assigned mathematical entities. The constrained LLM received a fixed 32-item benchmark list and returned the applicable skill descriptors without generating additional labels.

A curriculum–skill match was defined by a direct conceptual, procedural, representational, or analytical relationship between the curriculum content and the benchmark skill. Matches based only on shared wording, generic relevance, or relationships that were not supported by mathematical content were rejected. Given that the benchmark skills were non-mutually exclusive, one row could be matched with more than one skill. Rows without an accepted relationship were retained with an empty matched-skill set and a match count of zero.

Two row-level alignment measures were constructed: a binary indicator of whether the row matched at least one benchmark skill, and the number of benchmark skills matched to the row. At the course–entity level, skill coverage was measured as the number of unique benchmark skills represented across the rows belonging to each course–entity combination.

Formally, $C$ denotes the set of courses and $c \in C$ indexes the course. $S$ denotes the final primary analytical sample, and $i \in S$ indexes an extracted curriculum row. This study defined $B = \{b_1, b_2, \ldots, b_K\}$ as representing the complete set of benchmark skills, which is a data-intensive scientific-practice benchmark based on skills associated with the occupational profile of Data Scientists in the O*NET database. Regarding each curriculum row $i$, the ontology-constrained mapping procedure produced a set of matched benchmark skills, denoted as $M_i\subseteq B$.

At the row level, alignment was measured using a count measure and a binary indicator. The match count $m_i$ was defined as the number of benchmark skills that matched curriculum row $i$:
\begin{equation}
    m_i = |M_i|
\end{equation}
A binary match indicator $h_i$ was constructed to indicate whether the row matched at least one benchmark skill.
\begin{equation}
    h_i = 1\ (m_i>0)
\end{equation}

The primary group-level alignment measures were "skill\_match\_rate" and "mean\_match\_count". For any analytic group $G\subseteq S$, such as a course syllabus, mathematical domain, or course–entity group, "skill\_match\_rate" was calculated as the proportion of rows in the group that matched at least one benchmark skill:
\begin{equation}
    skill\_match\_rate_G=\frac{1}{\left\lvert G \right\lvert}\sum_{i\in G}h_i
\end{equation}
"Mean\_match\_count" was calculated as the average number of benchmark skills matched by curriculum rows in the group:
\begin{equation}
    mean\_match\_count_G=\frac{1}{\left\lvert G \right\lvert}\sum_{i\in G}m_i
\end{equation}

In summary, "skill\_match\_rate" described the prevalence of any alignment within a group, whereas MeanMatchCount described the average number of benchmark skills matched per curriculum row. Unique skill coverage captured the breadth of distinct skills represented by the course-entity combination.

At the course–entity level, the analysis examined unique skill coverage. $G_{c, e}$ denoted the set of curriculum rows associated with mathematical entity $e$ in course $c$. Unique skill coverage was defined as the number of distinct benchmark skills covered by all rows in the course–entity group.

\begin{equation}
    U_{c, e} = \left|\bigcup_{i\in G_{c,e}} M_i\right|
\end{equation}
Unlike "mean\_match\_count", which averages row-level match counts, $U_{c, e}$ captures the breadth of distinct benchmark skills associated with a mathematical entity within a course.

\subsection{Cognitive-demand measure}
Cognitive demand was represented by a continuous, Bloom-oriented Cognitive Score that was computationally generated rather than through generative-LLM judgment or human coding. The scoring framework used the six anchors presented in Table \ref{tab:bloom_anchors}~\citep{krathwohl2002revision}.

\begin{table}[!htbp]
\centering
\caption{Bloom-Oriented Cognitive-Demand Anchors}
\label{tab:bloom_anchors}

\begin{tabular}{
    @{}
    >{\centering\arraybackslash}p{0.12\linewidth}
    >{\centering\arraybackslash}p{0.18\linewidth}
    >{\centering\arraybackslash}p{0.60\linewidth}
    @{}
}
\toprule
\textbf{Level} & \textbf{Category} & \textbf{Anchor Verbs} \\
\midrule
1 & Remember &
define, list, recall, identify, recognize \\

2 & Understand &
explain, describe, summarize, interpret, classify \\

3 & Apply &
use, calculate, solve, graph, compute, implement \\

4 & Analyze &
analyze, compare, distinguish, organize, examine \\

5 & Evaluate &
evaluate, justify, critique, validate, assess \\

6 & Create &
create, design, construct, develop, model, formulate \\
\bottomrule
\end{tabular}

\vspace{0.5em}

\begin{minipage}{\linewidth}
\textit{Note.} The anchors operationalize a Bloom-oriented computational scoring procedure and do not represent independent human ratings of the complete curriculum objectives.
\end{minipage}
\end{table}
Regarding each row, the extracted action verb and its knowledge object were compared with the text representing each Bloom anchor, using spaCy semantic similarity. The category with the highest similarity was named the Bloom Level, and the similarity value was retained as the Bloom Confidence.

Bloom Confidence was normalized in Bloom levels. The final score was calculated as follows:

\begin{equation}
q_i = L_i + 0.99\widetilde{s}_i
\label{eq:cognitive_score}
\end{equation}

where $q_i$ is the Cognitive Score for row $i$, $L_i \in \{1,\ldots,6\}$ is the assigned Bloom level, and $\widetilde{s}_i$ is the Bloom Confidence value normalized within the assigned Bloom level.

This procedure preserved the ordered Bloom-level structure while differentiating rows assigned to the same level. When an original objective generated multiple action–object rows, each row received a separate score. Generic or low-information rows were excluded by using the aforementioned filtering procedures.

Cognitive demand was examined at three analytical levels. Row-level analyses used each row’s Cognitive Score. Objective–entity analyses used the mean and maximum scores within each objective–entity combination. Course–entity analyses used mean and maximum scores for each course–entity combination. The maximum captured the highest represented cognitive demand within a grouping, whereas the mean summarized the overall level.

Regarding aggregation group $A$, the cognitive demand was summarized using the following:

\begin{align}
\overline{Q}_{A}
&=
\frac{1}{|A|}
\sum_{i\in A}q_i,
\label{eq:mean_cognitive_score}\\
Q^{\max}_{A}
&=
\max_{i\in A}q_i.
\label{eq:max_cognitive_score}
\end{align}

The grouping set $A$ represented either an objective-entity combination or a course-entity combination. The mean summarized the overall cognitive demand represented within a group, whereas the maximum captured the highest observed level.

\subsection{Statistical analysis}
Descriptive analyses summarized the alignment by course and mathematical domain using the proportion of rows matching at least one benchmark skill and the mean number of matched skills per row. Spearman rank correlations were used to estimate the unadjusted associations between cognitive demand and the applicable alignment outcome at the row, objective–entity, and course–entity levels.

Adjusted associations were estimated using generalized linear models. Count outcomes, including matched-skill counts and unique-skill coverage, were modeled using Poisson models with log links. The binary indicator of any skill match was modeled using binomial models with logit links. Exponentiated estimates were reported as rate ratios for Poisson models and odds ratios for binomial models.

\begin{equation}
g\left(E[Y_i \mid X_i,\mathbf{C}_i]\right)=\beta_0+\beta_1X_i+\sum_{j=1}^{J-1}\gamma_jC_{j,i},
\label{eq:adjusted_glm}
\end{equation}

$Y_i$ denoted the applicable alignment outcome, $X_i$ denoted the corresponding cognitive-demand measure, and $C_{j,i}$ was an indicator for $j$. This five-course pathway implied $J=5$. Poisson GLMs with log links were used for count outcomes and binomial GLMs with logit links were used for binary outcomes. Standard errors were clustered using the ontology-assigned mathematical Entity\_Group. Exponential coefficients were reported as rate ratios for Poisson models and odds ratios for binomial-logit models.

All eight adjusted models reported in Table \ref{tab:cognitive_models} included course fixed effects to account for baseline differences across the five courses. Standard errors were clustered by the ontology-assigned mathematical Entity\_Group because rows assigned to the same entity group could share content structure, mapping decisions, and benchmark-matching logic, and could not be assumed to be fully independent. These models estimated conditional associations and were not causally interpreted.

\subsection{Traceability and methodological boundaries}
The workflow preserved the original objective, extracted action and object, cognitive input, ontology assignment, curriculum classification, benchmark-skill matches, and classification rationale for each record. This linked structure made it possible to trace the derived evidence back to the source curriculum and inspect the decisions at each stage of the pipeline. 

As presented in Figure \ref{fig:pipeline}, the framework supported configurable human-review checkpoints. Researchers or subject-matter experts can examine candidate mappings and compare them with the original curriculum objectives, flag uncertain classifications, document decision rationales, and approve or revise mapping records when additional validation is required. Given that the original text and all intermediate fields were retained, the proposed revisions could be recorded without removing the preceding model output, thereby preserving an auditable evidence chain. 

Therefore, human review is incorporated as a supported governance mechanism rather than being replaced by generative AI. The constrained ontology, predefined benchmark labels, structured outputs, and preserved source records collectively provide a basis for transparent inspection and potential replication. In this framework, auditability refers to the capacity to examine and document how curriculum evidence is transformed rather than the assumption that model-generated classifications are inherently authoritative.

\section{Results}\label{sec5}

\subsection{Construction of the Primary Analytic Sample}
\label{sec:sample_results}

The staged filtering procedure produced 2,708 quality-filtered curricula (Table~\ref{tab:sample_construction}). After course-scope filtering, 1,655 rows remained, including the records classified as a \textit{General\_Topic} or \textit{Instructional\_Noise}. Restricting this intermediate dataset to the course-scope-valid \textit{Core\_Math} records resulted in a primary sample of 1,463 curriculum rows across the five-course mathematics pathway.

The primary sample formed 1,203 objective-entity combinations and 154 observed course-entity combinations. The row-level sample was used for course- and domain-level summaries, and row-level models. The aggregated samples supported the objective- and course-entity analyses.

\begin{table}[!htbp]
\centering
\caption{Construction of the Primary Analytic Samples}
\label{tab:sample_construction}

\renewcommand{\arraystretch}{1.35}

\begin{tabular*}{0.96\linewidth}{
    @{\extracolsep{\fill}}ccc@{}
}
\toprule
\textbf{Sample Stage}
& \textbf{Rows}
& \textbf{Role in Analysis} \\
\midrule
Quality-filtered rows
& 2,708
& Diagnostic sample \\

Course-scope-filtered rows
& 1,655
& Intermediate validation sample \\

Final \textit{Core\_Math} rows
& 1,463
& Primary row-level analyses \\

Objective--entity combinations
& 1,203
& Objective--entity analyses \\

Course--entity combinations
& 154
& Course--entity analyses \\
\bottomrule
\end{tabular*}

\vspace{0.6em}

\begin{minipage}{0.96\linewidth}
\raggedright
\textit{Note.} The quality-filtered sample included cross-course material. The course-scope-filtered sample continued to include non-core records classified as \textit{General\_Topic} or \textit{Instructional\_Noise}. The final primary sample retained only course-scope-valid \textit{Core\_Math} rows.
\end{minipage}
\end{table}

\subsection{Alignment Across Courses and Mathematical Domains}
\label{sec:course_domain_results}

The course-level alignment varied descriptively across the five-course pathway (Table~\ref{tab:course_alignment}). AP Calculus had the highest skill-match rate (0.869) and the highest mean match count (1.863). Algebra I and II had similar skill-match rates of 0.735 and 0.740, respectively, followed by AP Precalculus at 0.693. Geometry had the lowest course-level skill-match rate (0.491) and the lowest mean match count (0.865). These values described alignment with the selected O*NET Data Scientists occupational-skill benchmark and were not overall course quality measures.

\begin{table}[!htbp]
\centering
\caption{Course-Level Curriculum--Skill Alignment}
\label{tab:course_alignment}

\renewcommand{\arraystretch}{1.20}

\begin{tabular}{
    @{}
    >{\centering\arraybackslash}p{0.25\linewidth}
    >{\centering\arraybackslash}p{0.18\linewidth}
    >{\centering\arraybackslash}p{0.20\linewidth}
    >{\centering\arraybackslash}p{0.21\linewidth}
    @{}
}
\toprule
\textbf{Course}
& \textbf{Curriculum rows}
& \textbf{Skill-match rate}
& \textbf{Mean match count} \\
\midrule
AP Calculus    & 679 & 0.869 & 1.863 \\
Algebra II     & 262 & 0.740 & 1.477 \\
Algebra I      & 170 & 0.735 & 1.441 \\
AP Precalculus & 189 & 0.693 & 1.201 \\
Geometry       & 163 & 0.491 & 0.865 \\
\bottomrule
\end{tabular}
\end{table}

Domain-level summaries provided a more granular description of where the alignment occurred within the pathway (Table~\ref{tab:domain_alignment}). Among the eight reported domains, Statistics exhibited a skill-match rate of 1.000 and the highest mean match count (2.404). Calculus had a high skill-match rate (0.967) and mean match count (2.199), followed by Modeling, with a rate of 0.839 and a mean count of 1.617. Algebra and Functions had skill-match rates of 0.755 and 0.670, respectively.

The lowest reported domain-level values were observed for Trigonometry and Geometry. Trigonometry exhibited a skill-match rate of 0.512 and a mean match count of 0.780, whereas Geometry had a skill match rate of 0.279 and a mean match count of 0.471. These domain-level differences were descriptive, and no formal model comparing course- and domain-level explanatory power was estimated.

\begin{table}[!htbp]
\centering
\caption{Alignment Across the Eight Reported Mathematical Domains}
\label{tab:domain_alignment}

\renewcommand{\arraystretch}{1.30}
\setlength{\tabcolsep}{3pt}

\begin{tabular}{
    @{}
    >{\centering\arraybackslash}p{0.23\linewidth}
    >{\centering\arraybackslash}p{0.08\linewidth}
    >{\centering\arraybackslash}p{0.11\linewidth}
    >{\centering\arraybackslash}p{0.11\linewidth}
    >{\centering\arraybackslash}p{0.18\linewidth}
    >{\centering\arraybackslash}p{0.18\linewidth}
    @{}
}
\toprule
\textbf{Domain}
& \textbf{Rows}
& \textbf{Courses}
& \textbf{Entities}
& \textbf{Skill-Match Rate}
& \textbf{Mean Match Count} \\
\midrule
Calculus       & 392 & 2 & 13 & 0.967 & 2.199 \\
Functions      & 358 & 5 & 11 & 0.670 & 1.288 \\
Statistics     & 104 & 3 & 6  & 1.000 & 2.404 \\
Modeling       & 149 & 5 & 5  & 0.839 & 1.617 \\
Algebra        & 188 & 3 & 12 & 0.755 & 1.250 \\
Number Systems & 65  & 4 & 4  & 0.631 & 1.200 \\
Trigonometry   & 82  & 4 & 4  & 0.512 & 0.780 \\
Geometry       & 104 & 3 & 14 & 0.279 & 0.471 \\
\bottomrule
\end{tabular}

\vspace{0.6em}

\begin{minipage}{\linewidth}
\raggedright
\textit{Note.} Course-level summaries include all 1,463 course-scope-valid \textit{Core\_Math} rows. The eight displayed domains contain 1,442 rows. Twenty rows classified as \textit{Reasoning} and one row classified as \textit{Precalculus/Calculus} remain part of the primary sample but are not displayed in this table.
\end{minipage}
\end{table}

\subsection{Associations Between Cognitive Demand and Alignment}

\label{sec:cognitive_results}

Table~\ref{tab:cognitive_models} reports the associations between the cognitive demand and alignment at the row, objective-entity, and course-entity levels. At the row level, the Cognitive Score had small positive Spearman correlations with the match count ($\rho=.079$, $p=.003$) and the presence of any matched skill ($\rho=.084$, $p=.001$). However, neither association was significant in the adjusted models. The estimated rate ratio for the match count was 1.022 ($p=.378$), and the estimated odds ratio for any skill match was 1.091 ($p=.421$).

At the objective-entity level, the mean Cognitive Score was not significantly correlated with the match count ($\rho=.041$, $p=.155$) or any skill match ($\rho=.050$, $p=.084$). The Maximum Cognitive Score had a small positive correlation with the match count ($\rho=.063$, $p=.030$) and any skill match ($\rho=.060$, $p=.038$). None of the four corresponding adjusted models were statistically significant; the effect ratios ranged between 1.004 and 1.050, with $p$-values ranging between .480 and .893. At the course-entity level, the mean Cognitive Score was not significantly associated with the unique skill coverage in either the Spearman correlation ($\rho=.043$, $p=.594$) or the adjusted Poisson model (rate ratio $=1.027$, $p=.694$). Conversely, the maximum Cognitive Score was positively associated with unique skill coverage ($\rho=.244$, $p=.002$). This association remained statistically significant after including course-fixed effects and Entity\_Group-clustered standard errors (rate ratio $=1.161$, $p=.025$).

Across the eight adjusted models, the course-entity maximum Cognitive Score was the only cognitive-demand measure that retained a statistically significant association with its alignment outcome. This result indicated an association within the written curriculum evidence and did not establish that increasing cognitive demands cause broader occupational-skill coverage.

\begin{sidewaystable}[!htbp]
\centering
\caption{Associations Between Cognitive Demand and Alignment Across Analytic Levels}
\label{tab:cognitive_models}

\renewcommand{\arraystretch}{1.75}
\setlength{\extrarowheight}{2pt}

\begin{tabular*}{\linewidth}{@{\extracolsep{\fill}}lll r cc}
\toprule
\textbf{Analysis Level}
& \textbf{Cognitive-Demand Measure}
& \textbf{Alignment Outcome}
& \textbf{$N$}
& \textbf{Spearman $\rho$ ($p$)}
& \textbf{Adjusted Ratio ($p$)} \\
\midrule
Row & Cognitive Score & Match count & 1,463 & .079 (.003) & 1.022 (.378) \\
Row & Cognitive Score & Any matched skill & 1,463 & .084 (.001) & 1.091 (.421) \\
Objective-entity & Mean Cognitive Score & Match count & 1,203 & .041 (.155) & 1.004 (.887) \\
Objective-entity & Mean Cognitive Score & Any matched skill & 1,203 & .050 (.084) & 1.015 (.893) \\
Objective-entity & Maximum Cognitive Score & Match count & 1,203 & .063 (.030) & 1.020 (.480) \\
Objective-entity & Maximum Cognitive Score & Any matched skill & 1,203 & .060 (.038) & 1.050 (.656) \\
Course-entity & Mean Cognitive Score & Unique skill coverage & 154 & .043 (.594) & 1.027 (.694) \\
Course-entity & Maximum Cognitive Score & Unique skill coverage & 154 & .244 (.002) & 1.161 (.025) \\
\bottomrule
\end{tabular*}

\vspace{0.6em}

\begin{minipage}{0.96\linewidth}
\textit{Note.} Adjusted estimates are rate ratios for Poisson models of count outcomes and odds ratios for binomial-logit models of binary outcomes. All adjusted models include course fixed effects and standard errors clustered by the ontology-assigned mathematical \textit{Entity\_Group}.
\end{minipage}
\end{sidewaystable}

\section{Discussion and Conclusion}\label{sec6}

\subsection{Principal Findings and Contribution}
\label{sec:principal_findings}

The course-level findings indicated that the selected occupational skills were unevenly represented across the written mathematics pathway. AP Calculus showed the strongest direct course-level alignment, followed by Algebra II and Algebra I, while Geometry showed the weakest alignment. The domain-level results provided a more granular account of these patterns. Statistics, Calculus, and Modeling exhibited particularly strong direct alignment, whereas Algebra and Functions also exhibited substantial alignment. These domains included content that could be directly connected to quantitative representation, data analysis, modeling, variability, and change. The domain-level analysis revealed alignment patterns that were not apparent from course-level summaries alone.

However, Geometry required careful interpretation. Its weaker direct alignment did not indicate that Geometry was less important in the mathematics pathway. Spatial reasoning, measurement, proof, visual representation, and design may support scientific and engineering practices that are not well-represented by an occupational benchmark centered on data science. Similarly, the comparatively low direct alignment of Trigonometry may reflect the scope of the benchmark, rather than the broader educational contribution of the domain.

These findings illustrated the value and limitations of occupational alignment. An occupational benchmark can identify where particular external competency demands are visible in curricula; however, it cannot provide a complete evaluation of curriculum quality. Therefore, it should be used from a diagnostic perspective, along with disciplinary standards, educational aims, and other forms of curriculum evidence.

\subsection{Cognitive Demand and Analytic Level}
\label{sec:cognitive_interpretation}

The cognitive-demand results did not support the claim that higher-demand objectives automatically aligned more strongly with the occupational benchmark. Although the row-level Spearman correlations were positive, their magnitudes were small, and the corresponding adjusted models were not statistically significant. At the objective-entity level, the small bivariate associations involving the maximum Cognitive Score did not remain statistically significant in the adjusted models. Therefore, cognitive demands and occupational alignment should not be considered interchangeable.

This distinction was reasonable. An objective may involve analysis, evaluation, or creation, while addressing mathematical content that has no direct counterpart in the selected occupational skills. Conversely, a comparatively routine objective may still match a benchmark skill when its mathematical content provides a direct procedural or representational basis.

A different pattern appeared at the course-entity level. The maximum but not the mean Cognitive Score was positively associated with unique skill coverage after accounting for course-fixed effects and Entity\_Group-clustered standard errors. Within this curriculum, mathematical entities represented at a higher maximum cognitive-demand level tended to be connected to a broader set of occupational skills.

This result remained associational. This does not indicate that increasing the cognitive demand for an objective would cause broader skill coverage. The maximum score may capture the presence of particular objectives, the depth to which an entity is represented, or other features of the curriculum organization. However, the results suggested that row-level and aggregated curriculum evidence can reveal different patterns and that the analytic level should be explicitly specified when cognitive demand is related to curriculum alignment.

\subsection{Implications for Curriculum Audit and Design}
\label{sec:implications}

For curriculum researchers, these findings supported the examination of written curricula beyond the level of course titles. Course requirements alone do not show which mathematical entities are emphasized, how objectives are distributed across domains, or where the direct connections to an external competency benchmark occur. Row-, domain-, objective-, and course-entity-level summaries provided complementary descriptions of the internal structure.

An audit can serve as a diagnostic tool for curriculum designers. It can identify where data analysis, modeling, functional reasoning, quantitative representation, and related occupational competencies already exist in the intended curriculum. Additionally, it can identify domains in which these connections are less explicit. Such findings may inform the review of curriculum language, interdisciplinary connections, or the sequencing of objectives; however, they do not justify adding, removing, or replacing courses.

Therefore, a weaker alignment should invite examination, rather than automatic correction. For example, Geometry and Trigonometry may be connected to spatial data, measurements, simulations, physical systems, engineering designs, or visual reasoning in ways that are not captured by the present benchmark. Whether these connections should be made more explicit is a curricular judgment that requires disciplinary and local educational expertise.

\subsection{Limitations and Future Research}
\label{sec:limitations}

Several limitations define the scope of the conclusions. First, this study examined a five-course curriculum pathway. The reported distributions should not be generalized to other schools, districts, states, or national systems without additional cases. The transferable contribution is the audit procedure rather than the specific ranking of courses or domains.

Second, the data represented the intended or written curriculum. Curriculum documents did not establish what teachers taught, how students experienced instruction, or what they had learned. Therefore, this study did not measure students’ competence, preparedness, achievement, or career outcomes. Future studies should relate curriculum-documented evidence to classroom observations, instructional materials, student work, or assessments.

Third, the O*NET Data Scientists skill profile is a restricted occupational proxy. It does not represent all scientific practices and does not fully capture the experimental inquiry, spatial reasoning, disciplinary argumentation, collaboration, ethics, or the social dimensions of scientific work. Other studies may use different occupational profiles, disciplinary standards, or expert-developed benchmarks depending on the construct under examination.

Fourth, the results depended on the selected ontology, course-scope rules, benchmark descriptors, prompts, models, and computational procedures. The preserved records permitted inspection of these decisions; however, traceability was not equivalent to the demonstrated classification accuracy. Given that agreement with an independent human-coded reference set was not estimated, future validation work should consider comparing expert and model-assisted coding or assess stability across prompts and model versions.

Fifth, the Bloom-oriented Cognitive Score was computationally derived from the extracted action-object phrases. It represented an operational measure of cognitive demand rather than a complete evaluation of the complexity of an objective or instruction through which it might be enacted. Therefore, the significant course-entity maximum-score result should be interpreted as an exploratory association that requires replication.

These limitations identify directions for future studies. Multisite comparisons, independent human validations, alternative benchmarks, model-stability studies, and links to enacted curricula or student evidence may extend this study’s findings.

\subsection{Conclusion}
\label{sec:conclusion}

This study demonstrated how a constrained, generative-AI-assisted workflow can structure written curriculum to examine mathematics-occupation alignment. Direct alignment with O*NET Data Scientists’ occupational skills varied across courses and was differentiated when the mathematical domains were examined. Cognitive demand indicated limited adjusted associations at the row and objective-entity levels, whereas the maximum cognitive demand at the course-entity level was associated with broader unique skill coverage.

This contribution is neither a judgment of the quality of the mathematics pathway nor evidence of student readiness. Rather, it provides a traceable way of examining where a selected external competency benchmark is represented within the intended curriculum. Using explicit constructs, restricted labels, preserved source records, and appropriately limited interpretations, generative AI can assist curriculum research by making complex written evidence more structured, inspectable, and analytically comparable.

\section*{Statements and Declarations}

\noindent\textbf{Ethical Approval}\par
This study analyzed publicly available curriculum documents and occupational information. No human participants were recruited, and no identifiable personal information was collected or analyzed.

\noindent\textbf{Funding}\par
The author received no external funding for this research.

\noindent\textbf{Author's Contribution}\par
Qingyun Pei: Conceptualization, Methodology, Investigation, Data curation, Software, Formal analysis, Validation, Visualization, Writing,  review \& editing.

\noindent\textbf{Competing Interests}\par
The author declares no financial or non-financial competing interests relevant to the content of this article.

\noindent\textbf{Availability of data and materials}\par
The data used in this study were derived from publicly available curriculum documents published on school district websites and occupational information from the O*NET database. Further information regarding the data sources and processed analytical data is available from the corresponding author upon reasonable request.

\noindent\textbf{Acknowledgments}\par
The author acknowledges the professional English-language editing assistance provided by Editage.

\noindent\textbf{Use of Generative AI}\par
Generative AI tools were used to assist with manuscript organization, academic discussion, and language refinement. The author independently conducted the research, verified the analytical results, and reviewed and approved the final manuscript. The use of large language models as research instruments for ontology-constrained mapping is described separately in the Methods section.

\bibliography{sn-bibliography}

\end{document}